\documentclass[12pt,draftclsnofoot,onecolumn]{IEEEtran} \usepackage{amssymb}

\usepackage{blindtext}
\usepackage{amssymb}
\usepackage{amsmath}
\usepackage{graphicx}
\usepackage{cite}
\usepackage{citesort}
\usepackage{multicol}
\usepackage{amsfonts}
\usepackage{color}
\usepackage{subfigure}
\usepackage{bm}
\usepackage{epstopdf}
\usepackage{amssymb}
\usepackage{comment}
\usepackage{amsmath}
\allowdisplaybreaks[4]
\usepackage{booktabs}
\usepackage{multirow}
\usepackage{bmpsize}
\usepackage[ruled,linesnumbered]{algorithm2e}

\usepackage{lipsum}
\usepackage{stfloats}

\newtheorem{theorem}{\textbf{Theorem}}

\newtheorem{lemma}{\textbf{Lemma}}

\newtheorem{corollary}{\textbf{Corollary}}

\makeatletter
\def\ScaleIfNeeded{%
\ifdim\Gin@nat@width>\linewidth \linewidth \else \Gin@nat@width
\fi } \makeatother

\begin{document}
%

\title{{ACE-SL: Analog Computing Empowered Split Learning For Wireless Edge Intelligence}}

\author{Lifeng Wang, Yujin Yuan, Yicheng Yang, Yifei Zhu, \\Jingjing Zhang, Tao Yang, Chenyun Dai, Bo Tan
}

\maketitle

\begin{abstract}
Fully digital split learning (SL) can impose a heavy computational burden and considerable energy consumption on users, because users have to perform matrix-vector multiplication (MVM) operations in the digital domain and repeatedly exchange activations and gradients with the edge server in every training batch. To address this issue, we propose analog-computing-empowered SL (ACE-SL), an SL training framework that offloads the cut layer's MVM operations to the analog RF domain. Specifically, in forward propagation (FP), the edge server computes pre-activations from the received smashed data via analog-domain MVM, thereby reducing the edge server's digital computational burden. In backpropagation (BP), unlike conventional SL, in which the gradient with respect to the smashed data is computed at the edge server and sent back to the user, ACE-SL computes the cut layer's error signal at the edge server and transmits it to the user. This BP design enables each user to compute the error signal of the layer preceding the cut layer via analog-domain MVM, thereby reducing the user-side BP computational burden. The results confirm that the proposed ACE-SL significantly reduces the training latency and energy consumption of users compared with conventional fully digital SL.
\end{abstract}


\section{Introduction}
The emergence of interactive devices (e.g., AI glasses and neural bands) and the increasing adoption of human--robot interaction systems have accelerated the widespread deployment of edge intelligence~\cite{zhou2019edge,Yuncan2027,cyberyyc}. The latest 3GPP study has identified representative use cases in 6G networks, including distributed AI model training, AI model inference, and AI model management~\cite{3gpp2026}. 6G networks will not only provide high-rate, low-latency connectivity, but also directly participate in model execution, feature extraction, gradient transfer, and distributed intelligent collaboration. Future wireless networks must support scalable AI services while preventing the exponential growth of latency and energy consumption caused by large-scale model training and inference in both communication and AI computing.
 \begin{figure}
\centering
 \includegraphics[width=4.7in,height=2.8in]{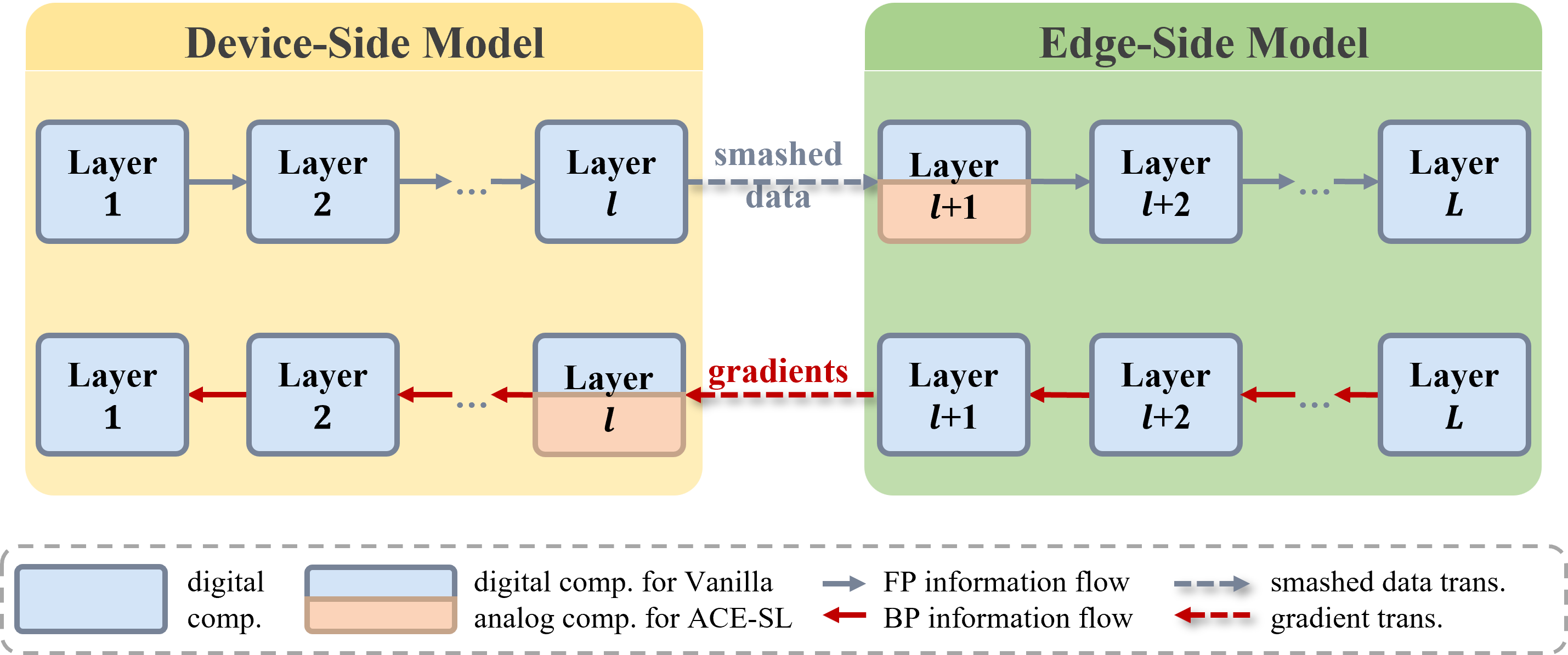}
\caption{Illustration of the SL system, where the model is partitioned at the cut layer $l$ into a device-side model and an edge-side model. During training, the smashed data (i.e., intermediate activations) are transmitted from the device to the edge server, while the backward gradients are transmitted in the reverse direction. Unlike vanilla SL, the proposed ACE-SL performs analog-domain MVM operations at the cut layer to enable energy-efficient and low-latency FP and BP.}
 \label{fig1}
\end{figure}
Resource-constrained terminals can hardly afford large models in computation, storage, and energy, while uploading all raw data to the cloud may incur prohibitive communication overhead, privacy leakage risks, and heavy burdens on backbone networks~\cite{Xuemin2021}. Split learning (SL)  has attracted considerable attention~\cite{GUPTA20181,Yansong2020,wuWen2023,HuLing}. In SL (Fig. 1), a model is partitioned between devices and an edge server, whereby only intermediate activations and their corresponding backward gradients across the cut layer are exchanged. Such partitioning reduces the computational and storage burden on the devices while keeping raw data locally, making SL appealing for both AI model training and inference~\cite{Tirana2025}.

Conventional AI model training and inference require massive digital matrix-vector multiplication (MVM) operations, and frequently accessing locally stored model weights and input data results in substantial energy overhead~\cite{Flavio2021}. Analog radio-frequency (RF) computing offers a low-cost alternative~\cite{ross2023multilayer,gao2026disaggregated,menshawy2026remotely}. Broadcasting model weights over the wireless channel and performing MVM in the physics domain enable fast and energy-efficient edge inference~\cite{gao2026disaggregated,menshawy2026remotely}. In addition, analog RF computing can be extended to multiuser scenarios by exploiting the spatial degrees of freedom offered by multiple antennas~\cite{Wentao2026}. However, existing analog RF computing studies have been largely confined to forward inference for edge applications.

The relationship between communication and computation is shifting from the current paradigm of communication resources provisioning computation tasks toward one in which the communication process itself is involved in computation and the wireless channel serves as a computing medium. In wireless edge intelligence systems with SL, an important open question is how the analog wireless link can be further integrated into neural networks as a trainable component while remaining effective throughout the entire training loop, i.e., serving as an essential part of both forward propagation (FP) and backward propagation (BP).
To this end, we present ACE-SL, an SL framework empowered by analog RF computing, in which the MVM operations at the cut layer are performed in the analog domain.

\section{System Descriptions}\label{System_description}
In the SL system, the device uploads the smashed data generated by FP at the cut layer to the edge server, and the edge server returns the BP gradients to the device, as shown in Fig. 2. These exchanges are repeated at every training iteration, incurring substantial communication overhead and high latency. In the vanilla SL system, all training-related information messages are first decoded in a fully digital manner before the model weights are updated. In contrast, the proposed ACE-SL enables simultaneous communication and computation at the cut layer during training.

\subsection{Analog Computing Empowered Split Learning (ACE-SL)}
During model training, ACE-SL employs analog RF computing to perform the MVMs required for both FP and BP at the cut layer.
Let the cut layer be layer \(l\), which comprises \({\cal N}(l)\) neurons, and let \(\mathbf{W}^{(l)}\) denote its associated trainable weight matrix,
which is optimized by minimizing the loss function \(\mathcal{L}\). In ACE-SL, the MVMs for computing the FP pre-activation $\mathbf{z}^{(l+1)}$ and the BP error
signal \(\boldsymbol{\delta}^{(l-1)}\) are performed in the analog domain.
 \begin{figure}
\centering
 \includegraphics[width=4.7in,height=2.8in]{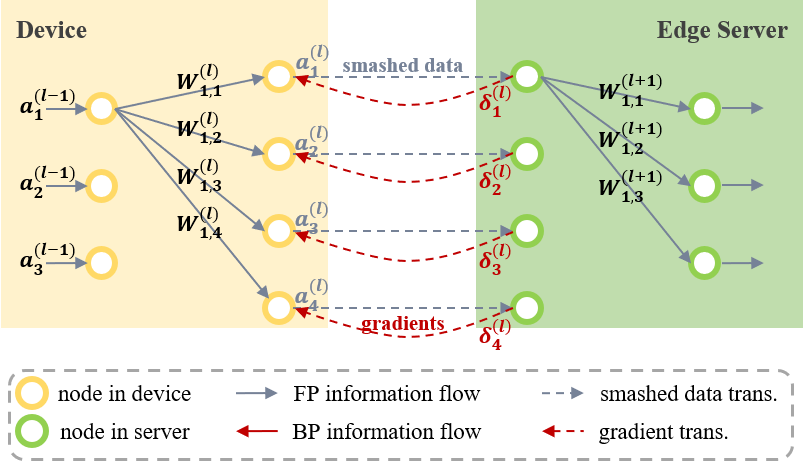}
\caption{Illustration of the training process in ACE-SL, where the error signal (pre-activation's gradient) of the cut layer is computed at the edge server and sent back to the device.}
 \label{fig1}
\end{figure}

\subsubsection{FP Computation at the Cut Layer}
In the FP process at the cut layer \(l\), the pre-activation \(\mathbf{z}^{(l+1)}\) at layer \(l+1\) is given by
\begin{align}\label{eq1}
\mathbf{z}^{(l+1)}=\mathbf{y}^{(l+1)}+\mathbf{b}^{(l+1)},
\end{align}
where $\mathbf{y}^{(l+1)}=\mathbf{W}^{(l+1)}\mathbf{a}^{(l)}$
is the MVM result, $\mathbf{W}^{(l+1)}$ is the weight matrix, and
$\mathbf{b}^{(l+1)}$ is the bias vector.
The analog-domain MVM is implemented by multiplying two RF waveforms
in the time domain using a passive mixer. The corresponding baseband processing is detailed in~\cite{gao2026disaggregated} for the single-user case and in~\cite{Wentao2026} for the multi-user case. In the proposed ACE-SL, these two RF waveforms correspond to the activation ($\mathbf{a}^{(l)}$) encoded RF waveform transmitted by the device and the weight ($\mathbf{W}^{(l+1)}$) encoded RF waveform generated locally by the edge server, respectively.
\subsubsection{BP Computation at the Cut Layer}\label{BP-ACE}
In the BP process, the error signal
$\boldsymbol{\delta}^{(l)}$ at the cut layer $l$ is given by
\begin{align}\label{error-sigeq}
\boldsymbol{\delta}^{(l)}
&=
\frac{\partial \mathcal{L}}{\partial \mathbf{z}^{(l)}}
=
\frac{\partial \mathcal{L}}{\partial \mathbf{a}^{(l)}}
\odot f'(\mathbf{z}^{(l)}) \nonumber\\
&=
\underbrace{
\left(
\left(\mathbf{W}^{(l+1)}\right)^{T}
\boldsymbol{\delta}^{(l+1)}
\right)
}_{\text{MVM term}}
\odot f'(\mathbf{z}^{(l)}),
\end{align}
where $\mathbf{a}^{(l)}=f(\mathbf{z}^{(l)})$, $f$ is an
element-wise activation function, and $\odot$ denotes the
Hadamard product. Unlike conventional SL, in which the error
signal of the cut layer is computed at the device, ACE-SL
computes $\boldsymbol{\delta}^{(l)}$ at the edge server.
This design offers two benefits. First, the device no longer needs to compute the Hadamard product associated with the gradient of the smashed data. Second, the MVM
$\left(\mathbf{W}^{(l)}\right)^{T}\boldsymbol{\delta}^{(l)}$
required to compute $\boldsymbol{\delta}^{(l-1)}$ can be
performed using analog RF computing. Specifically, the edge
server transmits an RF waveform encoding
$\boldsymbol{\delta}^{(l)}$, while the device locally generates
an RF waveform encoding $\left(\mathbf{W}^{(l)}\right)^{T}$. These two waveforms
enable the analog-domain evaluation of
$\left(\mathbf{W}^{(l)}\right)^{T}\boldsymbol{\delta}^{(l)}$.

To compute $\boldsymbol{\delta}^{(l)}$ at the edge server
without incurring additional forward-propagation (FP)
communication overhead, the server must obtain
$f'(\mathbf{z}^{(l)})$ without receiving the pre-activation
vector $\mathbf{z}^{(l)}$. Assuming that the edge server knows the
activation function $f$, its derivative can be reconstructed
from the activation\footnote{Note that $\mathbf{a}^{(l)}$ is available at the edge server
because it is transmitted to the server during FP.} alone for several widely
used activation functions:
\begin{itemize}
  \item \emph{Sigmoid}~\cite{goodfellow2016deep}:
  \begin{equation}
  f'(\mathbf{z}^{(l)})
  =
  \mathbf{a}^{(l)}
  \odot
  \left(\mathbf{1}-\mathbf{a}^{(l)}\right).
  \end{equation}

  \item \emph{Tanh}~\cite{goodfellow2016deep}:
  \begin{equation}
  f'(\mathbf{z}^{(l)})
  =
  \mathbf{1}
  -
  \mathbf{a}^{(l)}\odot\mathbf{a}^{(l)}.
  \end{equation}

 \item \emph{Rectified linear unit (ReLU)}~\cite{nair2010rectified}:
  \begin{equation}
  f'(\mathbf{z}^{(l)})
  =
  \mathbb{I}\!\left[\mathbf{a}^{(l)}>\mathbf{0}\right],
  \end{equation}
  where $\mathbb{I}[\cdot]$ denotes the element-wise indicator function,
  and the derivative at zero is set to zero.

  \item \emph{Parametric ReLU (PReLU)}~\cite{he2015delving}:
  \begin{equation}
  f'(\mathbf{z}^{(l)})
  =
  \mathbb{I}\!\left[\mathbf{a}^{(l)}>\mathbf{0}\right]
  +{\bm{\beta}} \odot \mathbb{I}\!\left[\mathbf{a}^{(l)}\leq\mathbf{0}\right],
  \end{equation}
  where $\bm{\beta}\geq\mathbf{0}$ is the coefficient vector controlling the
slopes of the negative parts.
  PReLU reduces to Leaky ReLU when all the entries of $\bm{\beta}$
  are fixed to the same non-negative constant~\cite{maas2013rectifier}, and recovers
  ReLU when $\boldsymbol{\beta}=\mathbf{0}$.
\end{itemize}
As such, the MVM term required to obtain
$\boldsymbol{\delta}^{(l-1)}$ is evaluated using analog RF
computing. Then, the resulting error signal is used to compute
the weight gradient $\frac{\partial \mathcal{L}}{\partial \mathbf{W}^{(l-1)}}=
\boldsymbol{\delta}^{(l-1)}\left(\mathbf{a}^{(l-2)}\right)^{T}$ at the device.

\subsection{Multiuser Systems with ACE-SL}
We evaluate the proposed ACE-SL architecture in terms of latency and energy consumption in a multiuser system, where an edge server simultaneously serves $K$ users, each employing a user-specific AI model that may differ from those of other users in architecture, parameter values, or both. For each user $k$, its cut layer $\nu_k$ is selected from $\Phi_k$, where $\Phi_k$ denotes the set of candidate cut layers.
\subsubsection{Training Latency}
According to the SL training procedure, the latency is analyzed in the following order: FP at each user, activation transmission, FP and BP at the edge server, gradient transmission, and BP at each user.

For both ACE-SL and vanilla SL, the FP delay of user $k$'s model in both schemes at the $r$-th training iteration is given by
\begin{align}\label{delay1}
\tau _{k,r}^{\rm UE,FP}  = \frac{{Z_k \eta_k^{\rm UE,FP} (\nu_k )}}{{\kappa f_k^{\rm UE}}},
\end{align}
where $Z_k$ is the number of samples in a single mini-batch of user $k$, $\eta_k^{\rm UE,FP} (\nu_k )$ is the computational cost per sample (FLOPs) when the cut layer is set to $\nu_k$, $\kappa$ the number of floating-point operations per clock cycle (FLOPS/cycle) and $f_k^{\rm UE}$ is the user's computational capability (cycles/s).

At each training iteration, each user transmits its activations to the edge server. The activation transmission delay of user $k$ is calculated as
\begin{align}\label{delay2}
\tau_{k,r}^{\rm UE,AT}  = \frac{\Xi_k(\nu_k)}{
B_{k,r}^{\rm UL} {\rm{log}}_2 \left(1 + \frac{{p_k G_k G_{\rm B} }}{N_o B_{k,r}^{\rm UL}}\left|h_{k,r}\right|^2\right)},
\end{align}
where $\Xi_k(\nu_k)$ is the total data size of the intermediate activations generated by user $k$ at cut layer $\nu_k$, $B_{k,r}^{\rm UL}$ is the uplink bandwidth allocated to user $k$, $p_k$ is the transmit power, $G_k$ and $G_B$ are the the effective transmit antenna gain and receive antenna gain, respectively, $N_o$ is the noise's power spectral
density (PSD), and $\left|h_{k,r}\right|^2$ is the large-scale fading channel power gain.

For user $k$'s model, the corresponding FP delay of the edge-side model in vanilla SL is given by
\begin{align}\label{delay3}
\tau _{k,r}^{\rm Edge,FP}  = \frac{{Z_k \eta_k^{\rm Edge,FP} (\nu_k )}}{{\kappa f_k^{\rm Edge}}},
\end{align}
where $\eta_k^{\rm Edge,FP} (\nu_k )$ is the FP computational cost per sample (FLOPs) of the edge-side model when the cut layer is set to $\nu_k$, and $f_k^{\rm Edge}$ is  allocated to user $k$ at the edge server (cycles/s). Since our ACE-SL directly performs MVM via analog RF computing, its computational cost for MVM operations at layer $\nu_k+1$ is negligible compared with that of digital MVM implementations~\cite{gao2026disaggregated}. Therefore, in ACE-SL, the FP delay of the edge-side model is reduced to
\begin{align}\label{delay4}
\widetilde{\tau} _{k,r}^{\rm Edge,FP} =\frac{Z_k\left(\eta_k^{\rm Edge,FP} (\nu_k )-2{\cal N}(\nu _k ){\cal N}(\nu _k  + 1)\right)}{\kappa f_k^{\rm Edge}}.
\end{align}

In vanilla SL, the BP delay of the edge-side model is given by
\begin{align}\label{delay5}
\tau_{k,r}^{\rm Edge,BP}=\frac{{Z_k \eta_k^{\rm Edge,BP} (\nu_k )}}{{\kappa f_k^{\rm Edge}}},
\end{align}
where $\eta_k^{\rm Edge,BP} (\nu_k )$ is the BP computational cost per sample (FLOPs) of the edge-side model. As described in Section~\ref{BP-ACE}, ACE-SL offloads the computation of the Hadamard product associated with the gradient of the smashed data to the edge server, and thus its BP delay at the edge server becomes
\begin{align}\label{delay55}
\widetilde{\tau}_{k,r}^{\rm Edge,BP}=\frac{Z_k \left(\eta_k^{\rm Edge,BP} (\nu_k )+{\cal N}(\nu_k)\right)}{\kappa f_k^{\rm Edge}}.
\end{align}

At each training iteration, the edge server transmits the smashed data's gradients to the users in conventional SL systems, and the corresponding gradient transmission delay for user $k$ is calculated as
\begin{align}\label{delay6}
\tau_{k,r}^{\rm Edge,grad}  = \frac{\Omega_k(\nu_k)}{R_{k,r}^{\rm DL}=
B_{k,r}^{\rm DL} {\rm{log}}_2 \left(1 + \frac{{p_{k,\rm B} G_k G_{\rm B} }}{N_{o}^k B_{k,r}^{\rm DL}}\left|h_{k,r}\right|^2\right)},
\end{align}
where $\Omega_k(\nu_k)$ is the data size of the smashed data's gradients, $B_{k,r}^{\rm DL}$ is the downlink bandwidth allocated to user $k$, $p_{k,\rm B}$ is the edge server's transmit power for the $k$-th user's data stream, and $N_{o}^k$ is the noise's PSD. Different from conventional SL systems, ACE-SL allows the edge server to transmit the cut layer's error signal $\boldsymbol{\delta}_k^{(\nu_{k})}$ (given in Eq.~\eqref{error-sigeq}) to the user, and the corresponding error signal transmission delay for user $k$ is $\widetilde{\tau}_{k,r}^{\rm Edge,grad}  = \frac{\widetilde{\Omega}_k(\nu_{k})}{R_{k,r}^{\rm DL}}$ with the data size $\widetilde{\Omega}_k(\nu_{k})$.

In vanilla SL, the BP delay of the user-side model is given by
\begin{align}\label{delay7}
\tau_{k,r}^{\rm UE,BP}=\frac{{Z_k \eta_k^{\rm UE,BP} (\nu_k )}}{{\kappa f_k^{\rm UE}}},
\end{align}
where $\eta_k^{\rm UE,BP}(\nu_k)$ is the BP computational cost per sample (FLOPs) of the user-side model. In contrast, ACE-SL first computes $\boldsymbol{\delta}^{(\nu_k)}$ at the edge server and then obtains $\left(\mathbf{W}^{(\nu_k)}\right)^{T}\boldsymbol{\delta}^{(\nu_k)}$ via analog-domain MVM at the device. Thus, its BP delay of the user-side model is reduced to
\begin{align}\label{delay77}
\widetilde{\tau}_{k,r}^{\rm UE,BP}=\frac{Z_k \widetilde{\eta} _k^{\rm UE,BP} (\nu_k )}{\kappa f_k^{\rm UE}},
\end{align}
where $\widetilde{\eta} _k^{\rm UE,BP} (\nu_k )=\eta_k^{\rm UE,BP} (\nu_k )-2{\cal N}(\nu _k-1 ){\cal N}(\nu _k)-{\cal N}(\nu _k )$ is the BP computational cost per sample (FLOPs) of the user $k$'s model in ACE-SL.

Based on the above analysis, we obtain the total training latencies of vanilla SL and ACE-SL for user $k$ as
\begin{align}\label{delay8}
\tau_k^{\rm Vanilla}=&\sum\limits_{r = 1}^{\Upsilon_k} \big(\tau _{k,r}^{\rm UE,FP}+\tau_{k,r}^{\rm UE,AT}+\tau _{k,r}^{\rm Edge,FP}\nonumber\\
&+\tau_{k,r}^{\rm Edge,BP}+\tau_{k,r}^{\rm Edge,grad}+\tau_{k,r}^{\rm UE,BP}\big)
\end{align}
and
\begin{align}\label{delay9}
\widetilde{\tau}_k^{\rm ACE}=&\sum\limits_{r = 1}^{\Upsilon_k} \big(\tau _{k,r}^{\rm UE,FP}+\tau_{k,r}^{\rm UE,AT}+\widetilde{\tau} _{k,r}^{\rm Edge,FP}\nonumber\\
&+\widetilde{\tau}_{k,r}^{\rm Edge,BP}+\widetilde{\tau}_{k,r}^{\rm Edge,grad}+\widetilde{\tau}_{k,r}^{\rm UE,BP}\big),
\end{align}
respectively, where $\Upsilon_k$ is the number of training iterations.

\subsubsection{Energy Analysis}
We focus on user-side energy consumption given the limited energy budgets of user devices. In vanilla SL, user's energy consumption for FP and BP computations at each training iteration is given by
\begin{align}\label{E11}
E_{k,r}^{\rm comp}=\alpha_k \frac{\eta _k^{\rm UE,FP} (\nu _k ) + \eta _k^{\rm UE,BP} (\nu_k )}{\kappa } Z_k  (f_k^{\rm UE})^2,
\end{align}
where $\alpha_k$ is the computation efficiency coefficient. The energy consumption of user $k$ to transmit the smashed data is $E_{k,r}^{\rm comm}=p_k\tau_{k,r}^{\rm UE,AT}$. As such, the total energy consumption for training user $k$'s model is
\begin{align}\label{E12}
E_{k}^{\rm Vanilla}=\sum\limits_{r = 1}^{\Upsilon_k} \left(E_{k,r}^{\rm comp}+E_{k,r}^{\rm comm}\right).
\end{align}

In ACE-SL, user's energy consumption for FP and BP computations at each training iteration is given by
\begin{align}\label{E13}
\widetilde{E}_{k,r}^{\rm comp}=\alpha_k \frac{\eta _k^{\rm UE,FP} (\nu _k ) + \widetilde{\eta} _k^{\rm UE,BP} (\nu_k )}{\kappa } Z_k  (f_k^{\rm UE})^2.
\end{align}
Therefore, the total energy consumption for training user $k$'s model in ACE-SL is
\begin{align}\label{E15}
\widetilde{E}_{k}^{\rm ACE}=\sum\limits_{r = 1}^{\Upsilon_k} \left(\widetilde{E}_{k,r}^{\rm comp}+E_{k,r}^{\rm comm}\right).
\end{align}

\subsection{Problem Formulation}
Since the edge server simultaneously supports the training of multiple user-specific AI models, cut layer selection and computing resource allocation need to be addressed. In this work, we aim to minimize the maximum per-user training delay by jointly optimizing cut layer selection and computing resource allocation. Specifically, in ACE-SL, the problem is formulated as
\begin{align}\label{pro-ACE}
&\mathop {\min}\limits_{\rm \boldsymbol{\nu},\mathbf{f}^{\rm Edge}}\mathop {\max}\limits_{k} T_k=\widetilde{\tau}_k^{\rm ACE}     \\
&\mathrm{s.t.} ~\mathrm{C1:}~\nu_k  \in \{ 1,...,L_k-1\},\forall k \in \{ 1,...,K\}, \nonumber \\
&~~~~~\mathrm{C2:}~E_k=\widetilde{E}_{k}^{\rm ACE} \le E_k^{\rm th},\forall k \in \{ 1,...,K\}, \nonumber \\
&~~~~~\mathrm{C3:}~\sum\nolimits_{k = 1}^K {f_k^{\rm Edge}}  \le f_{total}^{E},\nonumber \\
&~~~~~\mathrm{C4:}~f_k^{\rm Edge}\geq 0,\forall k \in \{ 1,...,K\}, \nonumber
\end{align}
where ${\rm \boldsymbol{\nu}}=[\nu_k]$ and $\mathbf{f}^{\rm Edge}=[f_k^{\rm Edge}]$. Constraint $\mathrm{C1}$ illustrates that the cut layer is selected among the layers; $\mathrm{C2}$ shows that user's energy $E_k$ is restricted to below a peak value $E_k^{\rm th}$; $\mathrm{C3}$ ensures that the total computing resources allocated to the users do not exceed the edge server's computing capacity $f_{ total}^{E}$.  Problem~\eqref{pro-ACE} is a non-convex constrained optimization problem. To solve this problem, we develop a safe RL algorithm.

\begin{figure}[t]
  \centering
  \includegraphics[width=3.5in,height=2.3in]{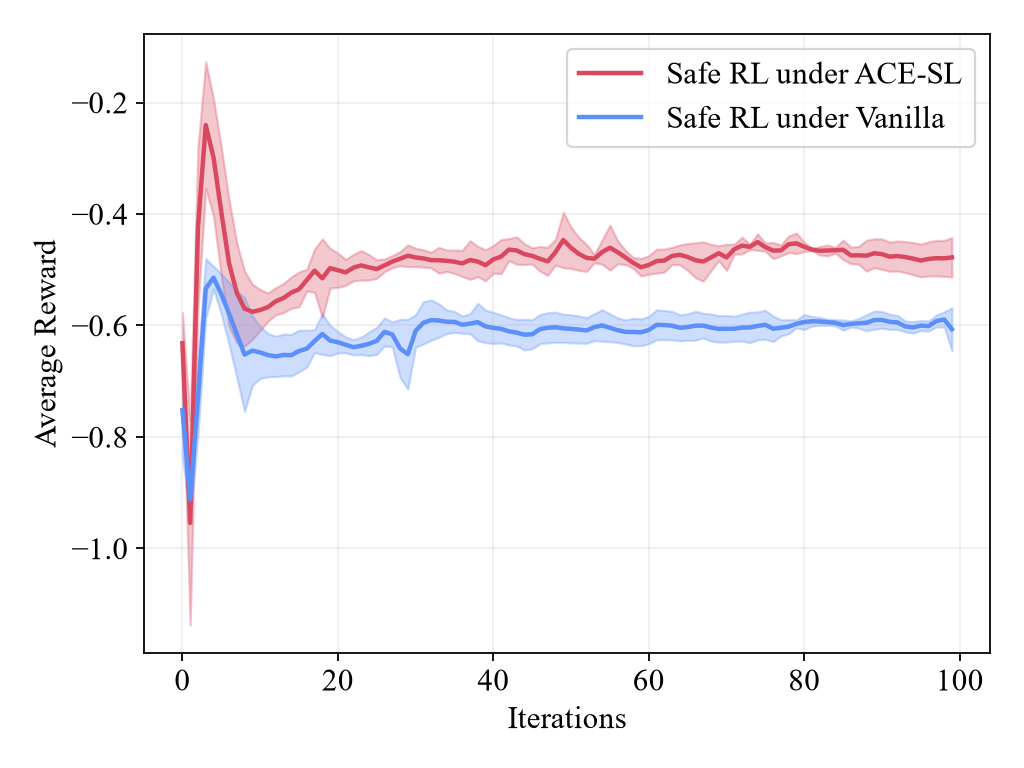}
  \caption{The convergence of safe RL under the proposed ACE-SL in comparison with the vanilla SL.}
  \label{fig:return}
\end{figure}
\section{Numerical Results}\label{sec:simulation}
This section provides numerical results to demonstrate the efficacy of the proposed algorithm. We train the safe RL policy with 5 random seeds. In the testing phase, each RL policy is evaluated over 300 episodes, and the mean and standard deviation of each metric across 1500 episodes are reported in the results. In the simulations, we consider three baselines as follows:
\begin{itemize}
  \item \textbf{Baseline1}: the proposed safe RL algorithm in the multi-user system with vanilla SL.
  \item \textbf{Baseline2}: equal computing resource allocation with random cut-layer selection in the multi-user system with ACE-SL.
  \item \textbf{Baseline3}: equal computing resource allocation with random cut-layer selection in the multi-user system with vanilla SL.
\end{itemize}

\begin{figure}
     \centering
    \subfigure[Effect of the computing resource allocation on the maximum per-user training delay.]{
         \centering
  \includegraphics[width=3.5in,height=2.3in]{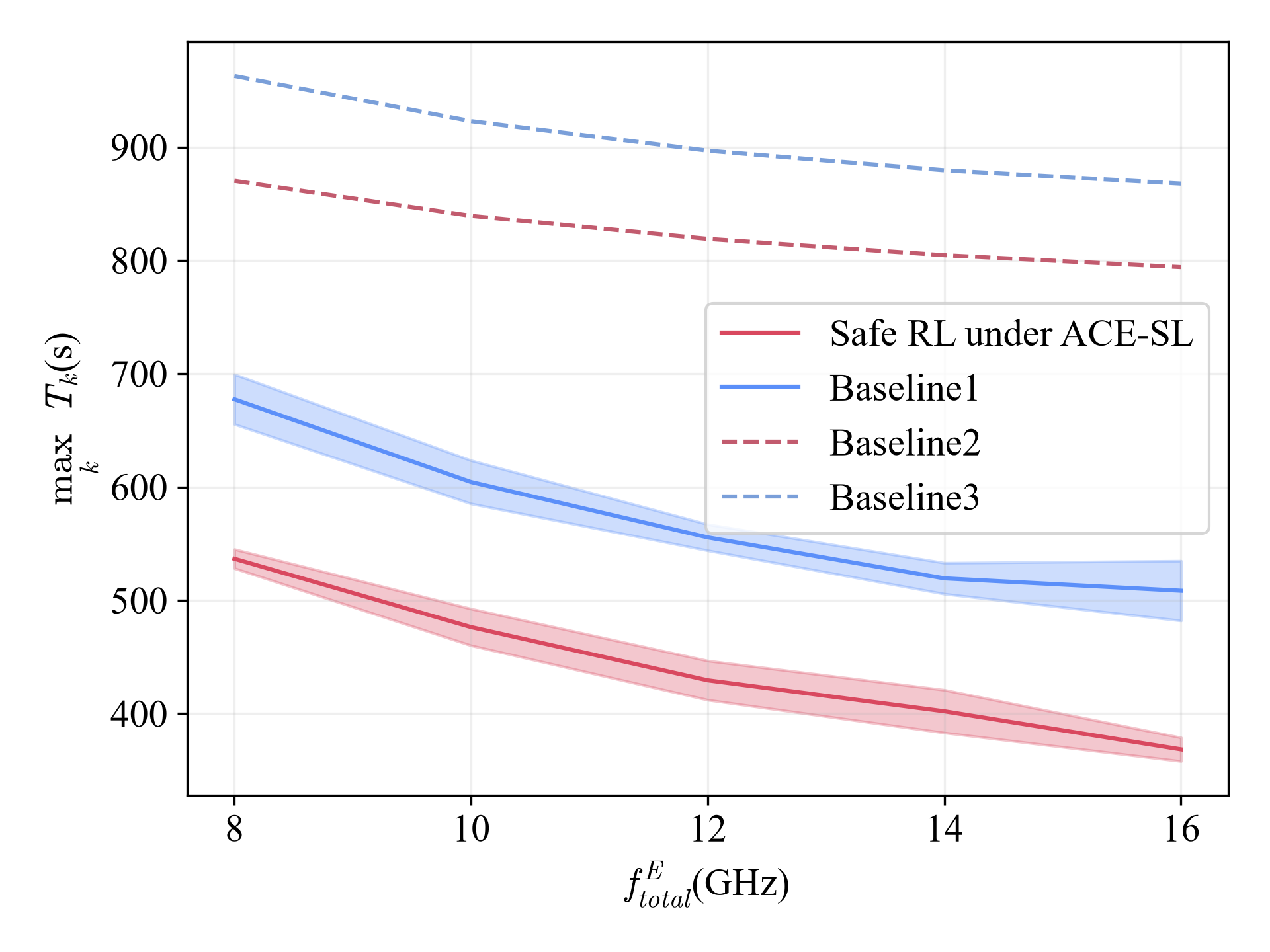}
\label{fig:computing-delay}
     }
     \subfigure[Effect of the computing resource allocation on the average energy consumption.]{
         \centering
\includegraphics[width=3.5in,height=2.3in]{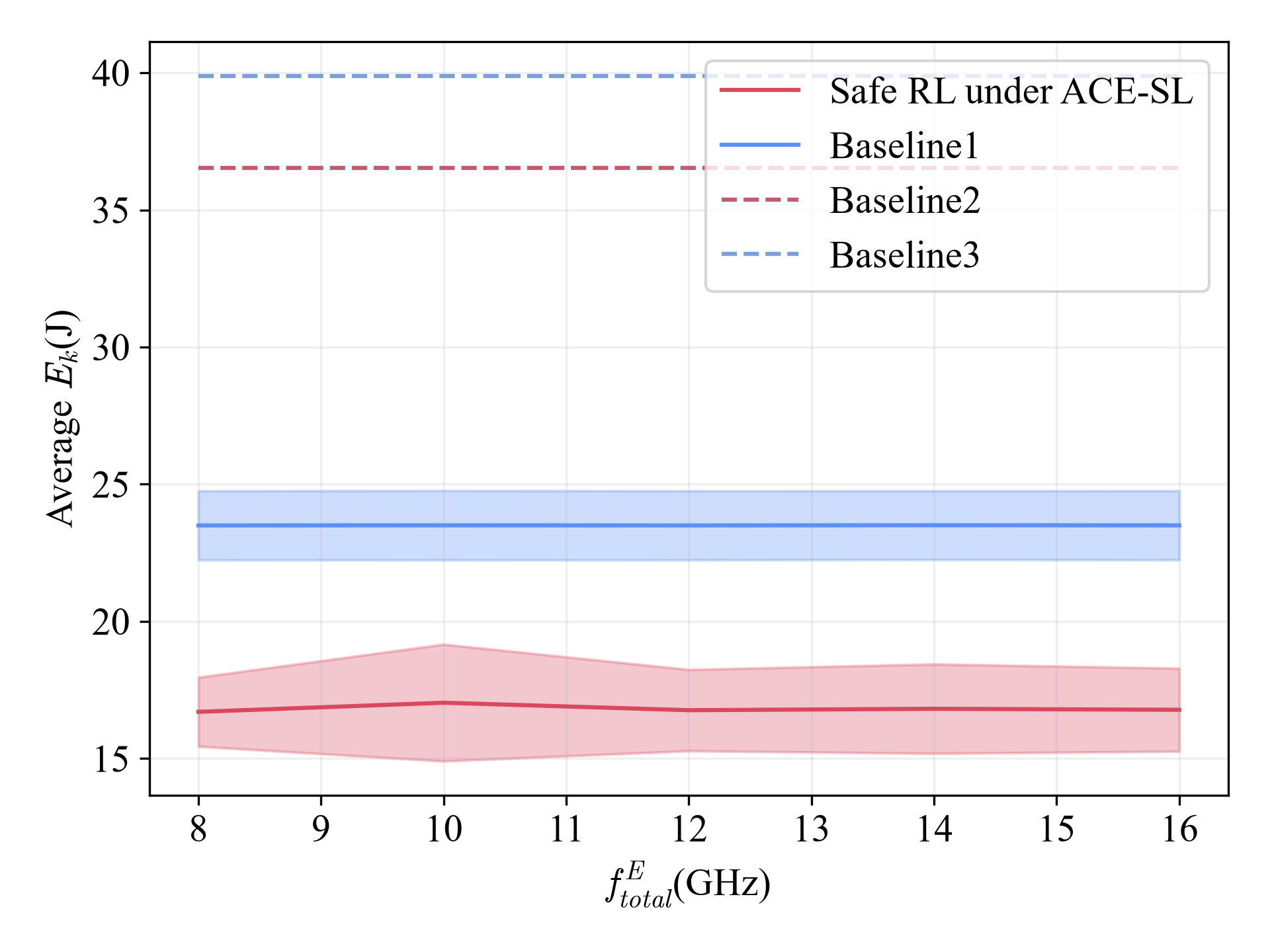}
  \label{fig:computing-energy}
    }
 \caption{Effect of the computing resource allocation with different levels of edge server's computing capacity.}
  \label{fig:computing-}
\end{figure}

Fig.~\ref{fig:return} shows that the proposed safe RL algorithm under ACE-SL achieves a higher average reward than that under vanilla SL. Moreover, it converges rapidly in both systems.

Fig.~\ref{fig:computing-} illustrates the effect of the computing resource allocation with different levels of edge server's computing capacity on the maximum per-user training delay and energy consumption. As shown in Fig.~\ref{fig:computing-delay}, the proposed safe RL algorithm under ACE-SL outperforms all the baselines. The significant delay reduction stems from the analog-domain MVM introduced at the cut layer in ACE-SL. Moreover, the delay of the proposed algorithm decreases more rapidly as the edge server's computing capacity increases than those of the baselines with fixed rules, which indicates that the proposed algorithm exploits the computing resources more efficiently. From Fig.~\ref{fig:computing-energy}, we observe that the proposed algorithm also achieves the lowest energy consumption for model training. Compared with the vanilla system in Baseline1 and Baseline3, ACE-SL saves the computational cost at the users.
\begin{figure}
     \centering
    \subfigure[Effect of the user's bandwidth on the maximum per-user training delay.]{
         \centering
  \includegraphics[width=3.5in,height=2.3in]{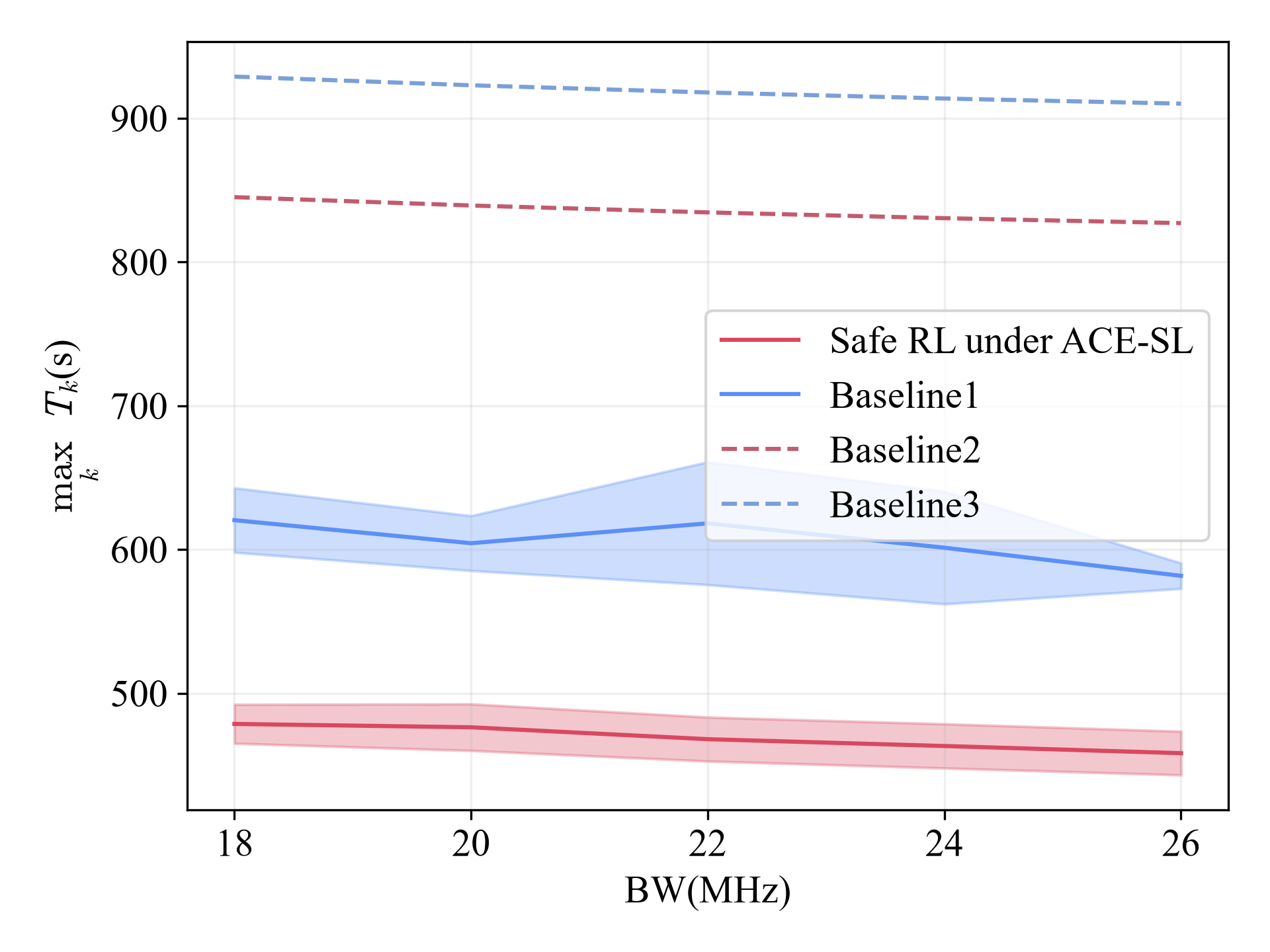}
\label{fig:BW-delay}
     }
     \subfigure[Effect of the user's bandwidth on the average energy consumption.]{
         \centering
\includegraphics[width=3.5in,height=2.3in]{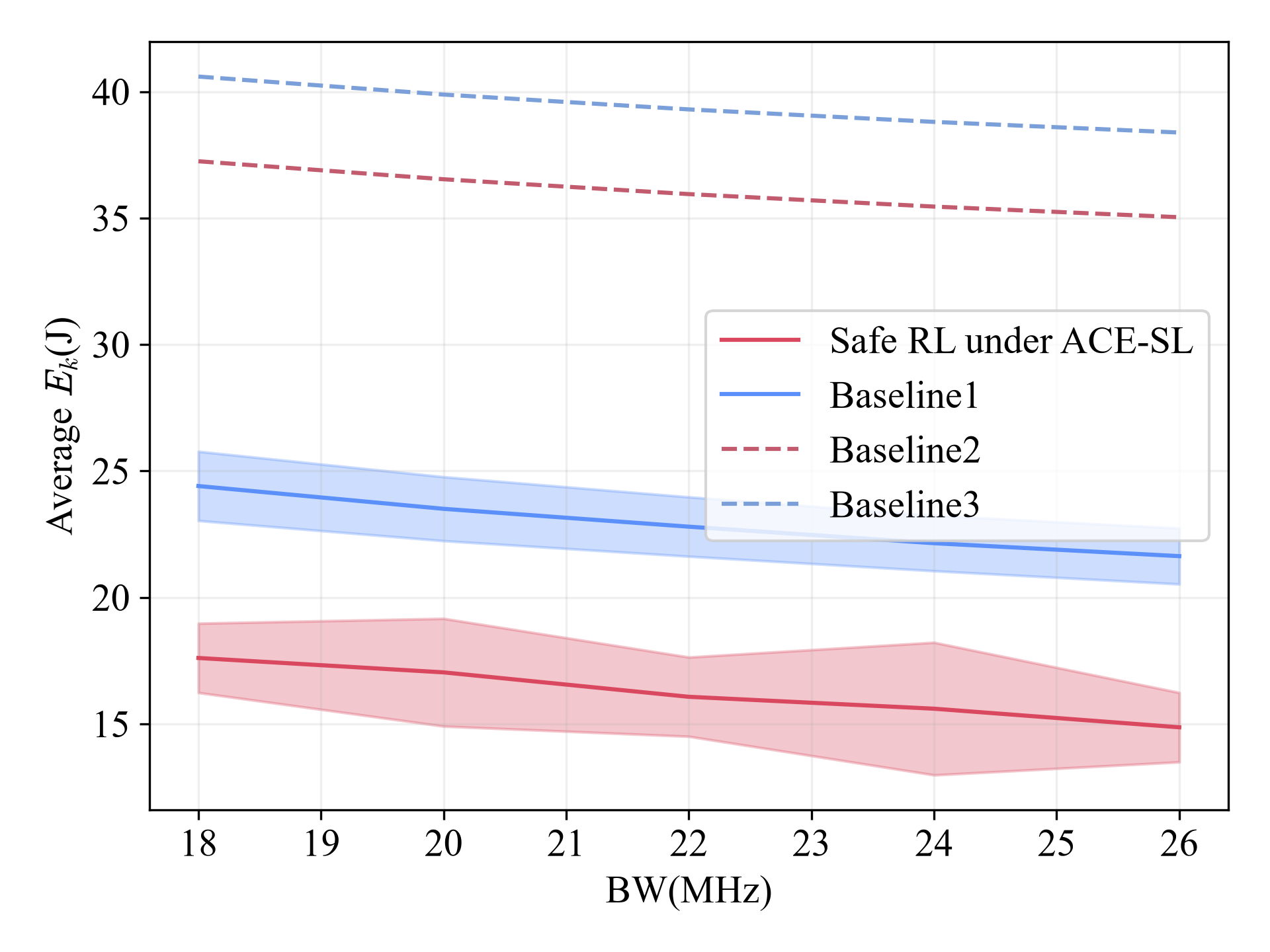}
  \label{fig:BW-energy}
    }
 \caption{Effect of the user's bandwidth (BW).}
  \label{fig:BW-}
\end{figure}

Fig.~\ref{fig:BW-} illustrates the effect of the user's bandwidth on the maximum per-user training delay and energy consumption. As shown in Fig.~\ref{fig:BW-delay}, the proposed safe RL algorithm under ACE-SL achieves the lowest maximum per-user training delay among all the schemes. Moreover, it exhibits a smaller performance fluctuation than Baseline1 as the bandwidth varies, indicating that the proposed algorithm adapts to the bandwidth variation more robustly. Fig.~\ref{fig:BW-energy} shows that the proposed safe RL algorithm under ACE-SL also achieves the lowest energy consumption. It is observed that the energy consumption of model training decreases with the bandwidth in both SL systems, since more bandwidth shortens the transmission time of the activations and error signals. Besides, the gap between the proposed algorithm and Baseline1 mainly comes from the computational cost saved at the users.

\section{Conclusion}\label{conclusion_section}
This paper presented ACE-SL, which performs the MVM operations at the cut layer via analog RF computing, thereby avoiding the fully digital computation in conventional SL. We further developed a safe RL algorithm in multi-user networks to jointly optimize the cut-layer selection and the computing resource allocation at the edge server. Simulation results demonstrated that the ACE-SL system significantly reduces the training latency and energy consumption compared with baseline schemes. Moreover, since model inference requires only the FP process, the analog RF computing-based FP process of ACE-SL can be directly adopted for model inference, thereby relieving the user-side computational burden and reducing the inference energy consumption compared to the fully digital counterpart.

\bibliographystyle{IEEEtran}

\end{document}